\documentclass[11pt,twoside]{article}

\usepackage{asp2023}

\aspSuppressVolSlug
\resetcounters

\begin{document}

\title{Learning the Radio Sky: Representation Learning from Visibilities to Data Archives}

\author{O. Bait$^{1,2}$, B. Mason$^{1}$, E. Lastufka$^{3}$, S. Voloshynovskiy$^{3}$, D. Schaerer$^{4}$, and E. Murphy$^{1}$}
\affil{$^1$National Radio Astronomy Observatory, 520 Edgemont Road, Charlottesville, VA 22903, USA}
\affil{$^2$The NSF-Simons AI Institute for Cosmic Origins, USA, 201 E. 24th Street, POB 4.102, Austin, Texas 78712-1229 \email{obait@nrao.edu}} 
\affil{$^{3}$Department of Computer Science, University of Geneva, 7 route de Drize, 1227 Carouge, Switzerland } 
\affil{{$^{4}$Observatoire de Gen\`eve, Universit\'e de Gen\`eve, 51 Chemin Pegasi, 1290 Versoix, Switzerland} }


\paperauthor{O.~Bait}{obait@nrao.edu}{0000-0003-2722-8841}{National Radio Astronomy Observatory}{}{Charlottesville}{VA}{22903}{USA}
\paperauthor{B.~Mason}{}{}{National Radio Astronomy Observatory}{}{Charlottesville}{VA}{22903}{USA}
\paperauthor{E.~Lastufka}{}{}{University of Geneva}{Department of Computer Science}{Carouge}{}{1227}{Switzerland}
\paperauthor{D.~Schaerer}{}{}{University of Geneva}{Observatoire de Gen\`eve}{Versoix}{}{1290}{Switzerland}
\paperauthor{S.~Voloshynovskiy}{}{}{University of Geneva}{Department of Computer Science}{Carouge}{}{1227}{Switzerland}
\paperauthor{E.~Murphy}{}{}{National Radio Astronomy Observatory}{}{Charlottesville}{VA}{22903}{USA}



\begin{abstract}
Radio astronomy is undergoing a transition in which efficient extraction of scientific information from ever-larger data volumes, rather than data acquisition, is becoming the limiting factor. The Square Kilometre Array, the next-generation Very Large Array, and the ALMA Wideband Sensitivity Upgrade will produce data at rates that make human inspection, and even human labelling, impractical. In this invited review we argue that self--supervised representation learning provides a general framework for applying artificial intelligence (AI) across the entire radio data lifecycle: from visibilities, through image reconstruction and large--scale survey analysis, to exploration and anomaly detection at the scale of an observatory archive. We illustrate this with existing work on self-supervised learning methods and foundation models, particularly in the radio domain. We then describe how these ideas could be extended to the observatory level through activities at the NSF--Simons AI Institute for Cosmic Origins (CosmicAI). We close with lessons learned, open challenges, and the need for shared radio datasets, benchmarks, and foundation models.
\end{abstract}



\section{Introduction}

Radio astronomy has always been a data-intensive discipline, but the coming decade marks a significant change. The Square Kilometre Array (SKA) will generate data at exabyte scales, with raw data rates that require most of the processing to happen in near real time and largely without human intervention \citep{Scaife2020}. In parallel, the next-generation Very Large Array (ngVLA) will deliver roughly ten times the sensitivity and resolution of the current VLA \citep{Murphy2018}, and the ALMA Wideband Sensitivity Upgrade (WSU) will increase correlated bandwidths and data rates by about an order of magnitude \citep{Carpenter2023}. The SKA precursors and pathfinders are already producing catalogues that cannot be inspected by eye. The LOFAR Two-metre Sky Survey (LoTSS) DR2 alone contains about 4.4 million sources \citep{Shimwell2022}. EMU on ASKAP \citep{Norris2021a,Hopkins2025}, VLASS \citep{Lacy2020} and the MeerKAT legacy surveys \citep[e.g.][]{Knowles2022} add tens of millions more. The data volumes that these next generation radio facilities will produce will make traditional processing chain (calibration, gridding, CLEAN-based deconvolution, source finding and cross-matching) a computational and human bottleneck at every stage. Additionally, some of the most unexpected discoveries of recent years, such as the odd radio circles \citep{Norris2021b}, the Galactic Centre radio bubbles \citep{Heywood2019} and long-period radio transients \citep{HurleyWalker2022}, came from careful visual inspection, not from automated pipelines. With surveys like EMU and VLASS, that kind of inspection no longer scales, which is a strong motivation for unsupervised and anomaly-detection methods.

Machine learning (ML) has been proposed as a solution to both problems for more than a decade \citep[see the reviews by][]{Baron2019,HuertasCompany2023,SmithGeach2023}. Most of the work to date, however, has been \emph{supervised} where a network is trained to reproduce labels provided by experts, by citizen scientists, or by an existing pipeline. This paradigm has been very productive, but it has various limiataions since labels are scarce, biased towards what we already know, and tied to one instrument or particular task \citep{Ndungu2023}.

In this paper, we argue for a shift in emphasis from \emph{learning labels} to \emph{learning representations}. Self-supervised learning (SSL) trains models on unlabelled data to produce compact embeddings that capture the structure of the data. These embeddings can then be used for many downstream tasks with little or no labelled data. Radio astronomy, with enormous volumes of unlabelled data and very few labels, is exactly the regime where this is advantageous. We also argue that representation learning is not only useful on science data products, where most astronomical ML has concentrated, but across the whole data lifecycle (Figure~\ref{fig:lifecycle}). This includes the raw visibilities, the imaging step, and the observatory archive itself.

\articlefigure[width=0.98\textwidth]{I201_f1.eps}{fig:lifecycle}{A schematic view of the radio data lifecycle (top row) and examples of AI methods applied at each stage (middle row). We propose that a shared, self-supervised representation of the data (bottom) can support all of these stages, and can be reused across different tasks, surveys and instruments.}

The rest of this paper follows this lifecycle. Section~\ref{sec:origins} briefly reviews the use of supervised learning largely focused on the extragalactic astronomy literature. Section~\ref{sec:ssl} summarises the key ideas of SSL and foundation models. Sections~\ref{sec:raw} and~\ref{sec:repr} discuss AI applied to visibilities and imaging data, and representation learning for survey images. Section~\ref{sec:obs} describes the extension of these ideas to observatory-scale data within the framework of CosmicAI. Section~\ref{sec:lessons} concludes with lessons learned and open challenges.

\section{Supervised Learning}
\label{sec:origins}
Neural networks have been used in astronomy since the early 1990s \citep[see reviews by][]{Baron2019,HuertasCompany2023} with several applications in classification. Recently several AI/ML work built supervised \emph{emulators} of computationally expensive analysis steps. A few examples include, \citet{Hezaveh2017} estimated strong-lens parameters roughly ten million times faster than maximum-likelihood modelling. \citet{Surana2020} reproduced MAGPHYS SED-fitting estimates of stellar mass, star-formation rate and dust luminosity for $\sim$$10^5$ GAMA galaxies. \citet{Grover2021} predicted bulge-to-total ratios from SDSS images for 20,000 galaxies in under a minute, compared with a few fits per minute for conventional decomposition. These studies demonstrated speed-ups of several orders of magnitude thus showing the potential of AI in acting as fast emulators to existing tasks in astronomy. 

\subsection{Supervised learning in Radio Astronomy}
\label{sec:raw}

Next we move our focus to radio astronomy, where one of the earliest applications of AI/ML included a CCN-based classifier of Fanaroff--Riley (FR) morphologies which were trained on a few hundred labelled FIRST sources \citep{Aniyan2017}, followed by increasingly sophisticated architectures \citep{Alhassan2018,Lukic2019,Becker2021}. Detection-plus-classification frameworks were trained on Radio Galaxy Zoo (RGZ) labels \citep{Banfield2015,Wu2019}. Architectures that build in rotational symmetry improved both accuracy and calibration \citep{ScaifePorter2021}. Much of these studies largely focused on science ready data products (e.g., continuum images, cubes etc).

Computationally most expensive and least ``AI-native'' part of the radio pipeline however is the step from visibilities to images. Here the key opportunity is to use the known physics of the measurement, the interferometric sampling operator, as part of the learning problem rather than treating the image as a given. A rapidly growing literature replaces or augments CLEAN with learned components. Below we broadly summarize the three approaches experimentated in the literature towards AI-driven radio imaging: 

\paragraph{Learned imaging}
 These include CNNs that fill in missing Fourier coverage \citep{Schmidt2022}, learned super-resolution deconvolution \citep{Connor2022}, and ``plug-and-play'' algorithms in which a learned denoiser acts as the prior inside an optimisation scheme \citep{Dabbech2022,Terris2023}. The R2D2 approach chains a series of networks to reach high dynamic range at a fraction of the cost of iterative methods \citep{Aghabiglou2024}. Deep generative priors have also been used in the imaging of M87* with the Event Horizon Telescope \citep{Feng2024}. That work makes explicit how strongly the choice of prior shapes the reconstruction.

\paragraph{Skipping the image: source localisation in the $uv$-plane}
In many extragalactic applications the image is only an intermediate product, and the scientific goal is a catalogue of source positions and fluxes. \citet{Taran2023} asked whether we can go directly from visibilities to source positions. Using 9\,164 simulated ALMA (Cycle 5.3 configuration) observations of deep extragalactic fields, they trained a network that takes sampled $uv$-data as input and outputs a source localisation map. With realistic noise it achieves roughly three times higher completeness than the standard CLEAN\,+\,PyBDSF pipeline for sources with $S/N=1$--10, with the largest gains at the faint end. It is also about 30 times faster than imaging followed by source detection.

\paragraph{Reconstruction with uncertainty using diffusion models}
Imaging is an ill-posed inverse problem, so a single ``best'' image has no measure of uncertainty which is important for detection of faint sources with confidence. \citet{Drozdova2024} used conditional denoising diffusion probabilistic models (DDPMs) to reconstruct sky models from dirty ALMA images. Because a diffusion model is a generative model, repeated sampling produces an \emph{ensemble} of plausible sky models for the same observation. The spread of this ensemble gives an uncertainty on each source's position and flux. The method reaches over 90\% completeness at $S/N\approx2$, well beyond classical methods, and we tested its robustness to observing conditions (precipitable water vapour) not seen during training. \citet{Lai2026} conditioned a latent diffusion model on closure invariants of EHT data and recovered the ring-like shadow of M87$^*$ independently of the usual calibration and imaging assumptions. These results highlight the power of generative models in radio image reconstruction with realistic uncertainty naturally tied in the modelling.

\section{Self-Supervised Learning and Foundation Models in a Nutshell}
\label{sec:ssl}

SSL replaces human labels with a \emph{pretext task} derived from the data. Contrastive methods such as SimCLR \citep{Chen2020} learn an encoder $f_\theta$ that maps two augmented views of the same image to nearby points in an embedding space, while pushing apart views of different images. Non-contrastive methods such as BYOL \citep{Grill2020} and DINO \citep{Caron2021} do away with negative pairs by matching a ``student'' network to a slowly updated ``teacher''. Masked-image modelling \citep[MAE;][]{He2022} learns by reconstructing randomly masked patches. A particularly interesting recent direction is the family of \emph{joint-embedding predictive architectures} (JEPAs). Rather than reconstructing masked pixels, as MAE does, or matching augmented views of the same image, as contrastive methods do, a JEPA predicts the \emph{representation} of masked regions of an image from the representation of the visible context \citep{Assran2023}. Trained at scale, these methods produce general-purpose \emph{foundation models} \citep{Bommasani2021} such as DINOv2 \citep{Oquab2024}, whose frozen features perform well on many tasks with only a simple linear ``probe'' on top.

In optical astronomy, SSL has susbtantially matured. Contrastive representations of SDSS images reduce the number of labels needed for morphology and photometric-redshift tasks \citep{Hayat2021}, and enable similarity search that has produced new strong-lens candidates \citep{Stein2022}. Pre-trained morphology models such as Zoobot \citep{Walmsley2022} show clear neural scaling behaviour with data and model size \citep{Walmsley2024,Smith2024}. Multimodal models such as AstroCLIP align images and spectra in a single embedding space \citep{Parker2024}, and recent ``omnimodal'' models combine dozens of data modalities \citep{Parker2025}. These are supported by large curated datasets such as the Multimodal Universe \citep{MMU2024}. Radio data are still largely missing from these efforts which we return to in Section~\ref{sec:lessons}.

In radio astronomy, SSL has been applied to RGZ sources with BYOL, which produces representations that outperform supervised baselines on MiraBest \citep{Slijepcevic2024}. Contrastive learning has been applied across multiple surveys \citep{Riggi2024}, and different SSL methods have been benchmarked for radio source classification \citep{Cecconello2025} and image similarity searche in large ALMA archives \citep{Stoehr25}. Most radio SSL work, however, still starts from curated cutouts centred on single sources. This inherits some of the selection effects that SSL is meant to avoid. We will discuss the applications of SSL in radio astronomy in the more detail in Section \ref{sec:repr}.

\section{Representation Learning for Radio Surveys}
\label{sec:repr}

\citet{Lastufka2024} studied whether SSL can be trained on radio survey images \emph{as they are}, without first building a catalogue and extracting centred cutouts. They trained DINO \citep{Caron2021} with ResNet-50 and vision transformer (ViT) backbones on random, source-rich crops from MeerKAT Galaxy Cluster Legacy Survey (MGCLS) images \citep{Knowles2022}. They explored which preprocessing steps and augmentations matter for radio data. The resulting models match the state of the art (trained on RGZ) for FRI/FRII classification. They also predict the number of compact sources in a crop through a simple linear regression, and do so much more accurately than the other models tested. About 20\,000 crops were sufficient for this performance. The overall outcome is that SSL scales naturally to wide-field surveys, avoids catalogue-driven selection effects, and reduces data preparation time significantly. The learned representation also carries information about the whole field, and not only about single, pre-selected objects.

A natural question is whether general-purpose foundation models trained on natural images can simply be reused. \citet{Lastufka2025} evaluated self-supervised, weakly supervised (multimodal), and distillation-based vision foundation models on optical and radio tasks, varying fine-tuning strategies and preprocessing. For optical galaxy morphology, all foundation models outperformed conventional supervised training, reaching F1 scores of about 0.87 with only 800 labelled images. For radio source \emph{detection}, foundation-model features reached equivalent or better performance than supervised approaches. For radio galaxy \emph{classification}, however, performance was generally poor and often fell short of traditional supervised models. The lesson is not that foundation models fail for radio. Rather, the \emph{distribution shift} between natural and radio images is real and depends on the task. Model choice, preprocessing and fine-tuning strategy need to be matched to it. \citet{Lastufka2026} then asked whether a better SSL objective can close this gap with far smaller models. They pre-trained very small ($\sim$6M-parameter) ViT-Tiny and EfficientNet-B0 encoders on unlabelled Radio Galaxy Zoo images with LeJEPA, SimCLR and BYOL, and evaluated them on three morphology classification datasets. At fixed model size, the choice of objective mattered a great deal. LeJEPA gave the strongest ViT-Tiny representations, outperforming the contrastive and bootstrap baselines. After fine-tuning, it matched or exceeded a distilled foundation model almost four times larger (22M parameters). Its latent space was also better organised. Different radio datasets were mapped close to one another, while remaining clearly separated from natural images. This suggests that the model learns features of the radio sky rather than of a particular survey or processing pipeline. Radio-aware pre-training strategies for transformers point in the same direction \citep{DeMarco2026}.

Once a survey is embedded in a well-behaved representation space, many tasks reduce to geometry. Similar objects are close together, so similarity search becomes a nearest-neighbour query. For example, EMUSE \citep{Gupta2025} fine-tunes a CLIP model on paired radio, infrared and text descriptions, so that $\sim$170,000 extended EMU sources can be searched with either an image or a text query. Rare objects lie in low-density regions, so anomaly detection becomes density estimation. Frameworks such as Astronomaly \citep{LochnerBassett2021} combine such scores with active learning, so that the system learns what a particular scientist finds interesting. Applied to MeerKAT data, this approach has already led to new and unusual radio sources \citep{Lochner2023}. Human-in-the-loop discovery built on SSL features is emerging as a powerful model for survey science \citep{MohaleLochner2024,LochnerRudnick2025}, alongside citizen science \citep{Vardoulaki2025} and complexity-based anomaly scoring \citep{Segal2023}. This, in our view, is the most promising route to using AI to systematically make new discoveries rather than by chance or manual exploration of data.

\section{Towards Observatory-Scale AI: CosmicAI}
\label{sec:obs}

Observatories generate far more than science images. Every observation produces calibration tables, quality-assurance (QA) metrics, pipeline logs, weather and monitor data. Much of this information is closely examined only when something goes wrong. Anomaly detection in this setting has two goals. The first is \emph{operational}: finding instrumental problems, radio-frequency interference (RFI) and data-quality issues early, which saves observing time and staff effort. The second is \emph{scientific}: finding the rare and unexpected signals hidden in archival data. Previous work has shown that learned models can detect RFI \citep{Akeret2017,Kerrigan2019,VafaeiSadr2020}, even without RFI labels \citep{Mesarcik2022}, and can monitor system health on LOFAR spectrograms \citep{Mesarcik2023}.

The NSF--Simons AI Institute for Cosmic Origins (CosmicAI)\footnote{\url{https://cosmicai.org/}} was established in 2024 to develop trustworthy, robust, explainable and efficient AI for astronomy. It is led by the University of Texas at Austin, with partners including NRAO, NOIRLab and several US universities. Its Observable Universe working group is developing AI methods that make the processing of data from telescopes such as ALMA, the VLA and the ngVLA more automated and reliable, to meet the data volumes of the coming decade. Two areas of focus are quality assurance, i.e.\ detecting anomalies in calibrated data that may need human attention, and segmenting spectral cubes with neural networks to accelerate and improve pipeline imaging. A bandpass anomaly-detection model based on scan statistics \citep{Xue26,Gazi26} improves on current production techniques by a factor of 3--4, and its deployment in production is being explored. This work relies on tools the team has developed at the Texas Advanced Computing Center (TACC), which make it possible to train on datasets the size of a full ALMA cycle. CosmicAI also funds seed-grant projects that broaden this effort: AI-accelerated error detection in radio interferometry (T.~Laskar, Univ.\ of Utah); a machine-learning pipeline for automated spectral labelling in the ALMA archive (A.~Lipnicky \& R.~Loomis, NRAO); an autonomous agent for processing interferometric calibrator datasets (U.~Rao Venkata \& B.~Kirk, NRAO/New Mexico Tech); and efficient inference of spectral-cube masks by transfer learning from video models (Z.~Al-Halah \& N.~Subedi, Univ.\ of Utah). CosmicAI is also building LLM-based tools for efficient archive access. MANNA\footnote{\url{https://github.com/NSF-Simons-CosmicAI-Institute/manna}} is a Model Context Protocol (MCP) server that gives LLM clients standard access to IVOA-compliant archives, including NRAO/ALMA and the NOIRLab Astro Data Lab. Quasar\footnote{\url{https://openreview.net/forum?id=XlPAFUraLK}} is an AI research assistant that turns natural-language questions into multi-step ALMA archive search and retrieval workflows.

\section{Lessons Learned and Open Challenges}
\label{sec:lessons}

\paragraph{1. Distribution shift is the norm, not the exception}
Radio images differ from natural images in their dynamic range, noise properties, point spread function and morphology. They also differ between telescopes, configurations and observing conditions. Our foundation-model benchmark \citep{Lastufka2025} and our robustness tests on reconstructions \citep{Drozdova2024} both show that performance depends strongly on whether training and deployment data match. Testing under realistic shifts (a new array configuration, a new survey, different weather) should become standard practice.

\paragraph{2. Uncertainty quantification is crucial for scientific applications}
A radio catalogue without uncertainities is of limited scientific use. Generative models provide a natural route to uncertainty through sampling \citep{Drozdova2024}, and simulation-based inference provides a principled framework for connecting learned summaries to physical parameters \citep{Cranmer2020}. Uncertainties must be \emph{calibrated}, however, and calibration must be checked on data that resemble the true sky.

\paragraph{3. Larger models are not always better}
Big general-purpose foundation models are an excellent starting point, especially when labels are scarce \citep{Lastufka2025}. But small, domain-specific models trained on far less data can match them on radio tasks, particularly when paired with a well-founded objective such as LeJEPA \citep{Lastufka2024,Lastufka2026}. They are also cheaper to fine-tune, to deploy near the data, and to run at the data rates of future telescopes. The right trade-off depends on the task, the compute budget and where in the lifecycle the model runs.

\paragraph{4. Radio needs shared data, benchmarks and foundation models}
UV/optical/IR astronomy benefits from large ML-ready datasets \citep{MMU2024} and multimodal models \citep{Parker2024,Parker2025}, which is still missing for the radio domain. The SKA Science Data Challenges \citep{Bonaldi2021,Hartley2023} and labelled sets such as MiraBest \citep{PorterScaife2023} are valuable, but we lack large, open, ML-ready collections of radio images, cubes and \emph{visibilities}, with commonaly agreed evaluation tasks. Building these, and including radio as a important modality in multimodal foundation models, is a community-scale task.

\paragraph{5. Language interfaces for radio observatory}
Large language models fine-tuned on astronomy \citep{Nguyen2023,deHaan2025}, semantic literature search \citep{Iyer2024} and agentic systems that operate analysis tools \citep{Sun2024} point to a future in which astronomers query archives in natural language. Early vision--language models for radio images are promising, but they remain sensitive to how prompts are phrased \citep{Riggi2025,Drozdova2025}. Well-behaved, well-tested representations of the data are what such systems will rely on to be trustworthy.

\section{Conclusions}

The central challenge facing radio astronomy in the era of next-generation radio telescopes (e.g., ngVLA, SKA, ALMA WSU) is that we will not be able to label our way through such large volumes of data which are currently utilized for various stages of the data lifecycle. Self-supervised representation learning offers a natural way forward. Models learn directly from the abundant unlabelled data, and the resulting representations can be used across tasks, surveys and instruments.

In this paper, we show that this approach is useful across the whole data lifecycle. It can localise sources directly from visibilities, reconstruct images with quantified uncertainty, learn useful representations from wide-field survey images, and, through on-going activities at CosmicAI, explore and monitor observatory data at scale. Making these methods trustworthy will require careful attention to distribution shift, uncertainty and physical knowledge, together with open data and benchmarks that the whole community can use. The tools are now mature enough that the key question is no longer whether AI will change how we do radio astronomy, but how carefully we build it.

\acknowledgements We thank the organisers of ADASS XXXVI 2026 for the invitation. This work was supported by the National Science Foundation under Cooperative Agreement 2421782 and the Simons Foundation grant MPS-AI-00010515 awarded to the NSF--Simons AI Institute for Cosmic Origins --- CosmicAI, https://www.cosmicai.org/. The authors acknowledge the Texas Advanced Computing Center (TACC) at The University of Texas at Austin for providing computational resources that have contributed to the research results reported within this paper. URL: http://www.tacc.utexas.edu. The authors declare the use of generative AI in performing a systematic literature search, summarizing texts and proofreading. 

\bibliography{I201}

\end{document}